# Electrical control of amplitude and phase in graphene–superconductor terahertz nanoplasmonic waveguide modulators

Samane Kalhor[a], Mingqi Zhang[a], and Kaveh Delfanazari[a,*]

[a] *Electronics and Nanoscale Engineering Division James Watt School of Engineering, University of Glasgow, Glasgow G12 8QQ, UK*

[*] Corresponding author: kaveh.delfanazari@glasgow.ac.uk, Dated: 29 Dec 2026

The integration of superconducting electrodynamics with electrically tunable two-dimensional materials offers new opportunities for active terahertz (THz) nanophotonics. Here, we introduce a hybrid nanoplasmonic waveguide integrating graphene, hexagonal boron nitride and the layered high-temperature superconductor $Bi_2Sr_2CaCu_2O_{8+\delta}$ (BSCCO), enabling electrical control of both amplitude and phase at deeply subwavelength scales. Through analytical modelling and numerical simulations, we reveal how superconducting electrodynamics and gate-tunable graphene conductivity jointly govern plasmonic mode coupling, electromagnetic confinement and dissipation. At 150 GHz, the hybrid architecture supports electromagnetic waveguiding through a 100 nm slot, corresponding to 1/20,000 of the free-space wavelength. Electrical gating enables an amplitude modulation efficiency of 0.065 dB $\mu m^{-1}$ and phase tunability of 1.49 rad $mm^{-1}$ at 10 K. Compared with an equivalent gold-based architecture, the superconducting waveguide exhibits reduced propagation loss, approximately 10% enhanced phase tunability and an 18% improvement in the amplitude-modulation figure of merit. Comparative investigations of conventional and high-temperature superconductors reveal material-dependent design principles for electrically reconfigurable nanoplasmonics. By harnessing superconducting electrodynamics and gate-tunable graphene, this work opens new opportunities for integrated THz nanophotonic circuits combining coherent radiation generation, guiding, amplitude and phase modulation, and detection within a unified superconducting material platform.

## Introduction

An electro-optic (EO) modulator, serving as a key component for various ranges of applications in a photonic system, modifies the amplitude, phase, or polarization of an optical signal using an electrical signal. It plays a crucial role in the optical links to deliver or read data in quantum computing, in data centre optical networks, and in mm-waves (between 30 GHz to 300 GHz) and terahertz (THz, 100 GHz-10 THz) high data rate wireless communication systems, including emerging THz-based quantum key distribution (QKD) applications [1–8]. Graphene-based modulators have been utilized in various configurations in optics [9–11] and THz [12] owing to their fast optoelectronic response, and excellent compatibility with the existing modulator technology [13]. The modulation of graphene EO modulators is based on tuning the graphene’s absorption characteristics through electrical gating. Additionally, several metamaterial and waveguide structures have been employed for THz wave modulation utilizing graphene [14,15]. Plasmonic-based modulators hold significant promise for building integrated nanoscale photonic circuits thanks to their high deep-subwavelength mode confinement [16,17]. The integration of graphene with high-transition temperature (HTS) van der Waals (vdW) superconductors with their strong cubic nonlinearity in a plasmonic waveguide brings the optoelectronic devices closer to practical applications owing to the controlled response of the integrated device to different external stimuli. HTS has the capability of modulating electromagnetic waves through various approaches such as temperature, magnetic field, and current, which originate from changes in the density of Cooper pairs as superconducting carriers. In addition, HTS offers a wide range of applications, from near zero Kelvin temperatures to above liquid nitrogen temperatures [18].

Here, we present the demonstration of the design, simulation and modelling of plasmonic waveguides made from $Bi_2Sr_2CaCu_2O_{8+\delta}$ (BSCCO) HTS vdW which is hybridized with graphene and hexagonal boron nitride (h-BN). The slot plasmonic waveguide (SPW), which supports the propagation of surface plasmon polaritons (SPPs) is a promising candidate for the implementation of deep subwavelength field confinement [19,20] and realizing nanoscale modulators for chip-scale integration. BSCCO has the main role in intrinsic Josephson junction (IJJs) based emitters and tunable light sources [21–29] with the capability of light emission from a few gigahertz (GHz) to 11 THz [30–37]. Recently, we have shown that BSCCO THz emitters remains operational for over 11 years after fabrication [38]. Our previous studies focused on ultrafast switches and metamaterials based on BSCCO superconductor [39–41]. In this investigation, building on our previous demonstration of BSCCO-based THz emitters[21,42] and detectors[43], we present one further step towards a fully integrated BSCCO THz photonic architecture. The development of BSCCO-based active modulator is vital to bridge the functionality of THz generation and detection by enabling the controlled signal transport and processing within the common material platform. In the first part, we investigate a superconductor/dielectric/superconductor (SDS) waveguide composed of BSCCO as superconductor elements in which SPPs propagate through the middle air (as dielectric). The modal characteristics of the SDS waveguide are optimized by changing the width of the air gap at $T$=10 K and frequency of $f$=0.1 THz, followed by the investigation of the temperature dependence modal properties.

In the second part of the paper, we explored the SPW consisting of an air slot within BSCCO thin film on $SiO_2$. This configuration, unlike our previous work[15], represents a step toward more technologically accessible and fabrication friendly architecture. In the second part of the paper, the SPW consisting of an air slot within BSCCO thin film on $SiO_2$ is explored. Then, the dependence of modal properties of bare slot BSCCO waveguide on its structural parameters is investigated at the temperature $T$=10 K, significantly below $T_c$. The proposed SPW is optimized to operate at 150 GHz. Moreover, by integrating graphene and h-BN layers with the BSCCO SPW waveguide, the dependence of the absorption coefficient of the waveguide on its structural parameter is determined. Additionally, the dependence of modulation efficiency (ME) and the figure of merit (FOM) of the waveguide, between the two states of $V_g$=0 V and -120 V, on structural parameters are studied. Finally, the modulation of waveguide’s absorption at different temperatures, ranging from $T$=10 K to $T$=90 K (above $T_c$ =85 K), and at different applied voltages, between $V_g$=-120 V and 100 V, in a constant structural parameter is investigated. The ME rises from 0.065 dB/μm to 0.105 dB/μm when temperature increases from $T$=10 K to 90 K, while FOM stays approximately constant at 0.15. In addition, a comparison of the proposed waveguide to a waveguide composed of yttrium barium copper oxide (YBCO) superconductor shows that BSCCO offers better functionality than YBCO. This study provides a new route for designing voltage-tunable active hybrid nanoplasmonic THz waveguides as efficient on-chip low-loss cryogenic optical links.

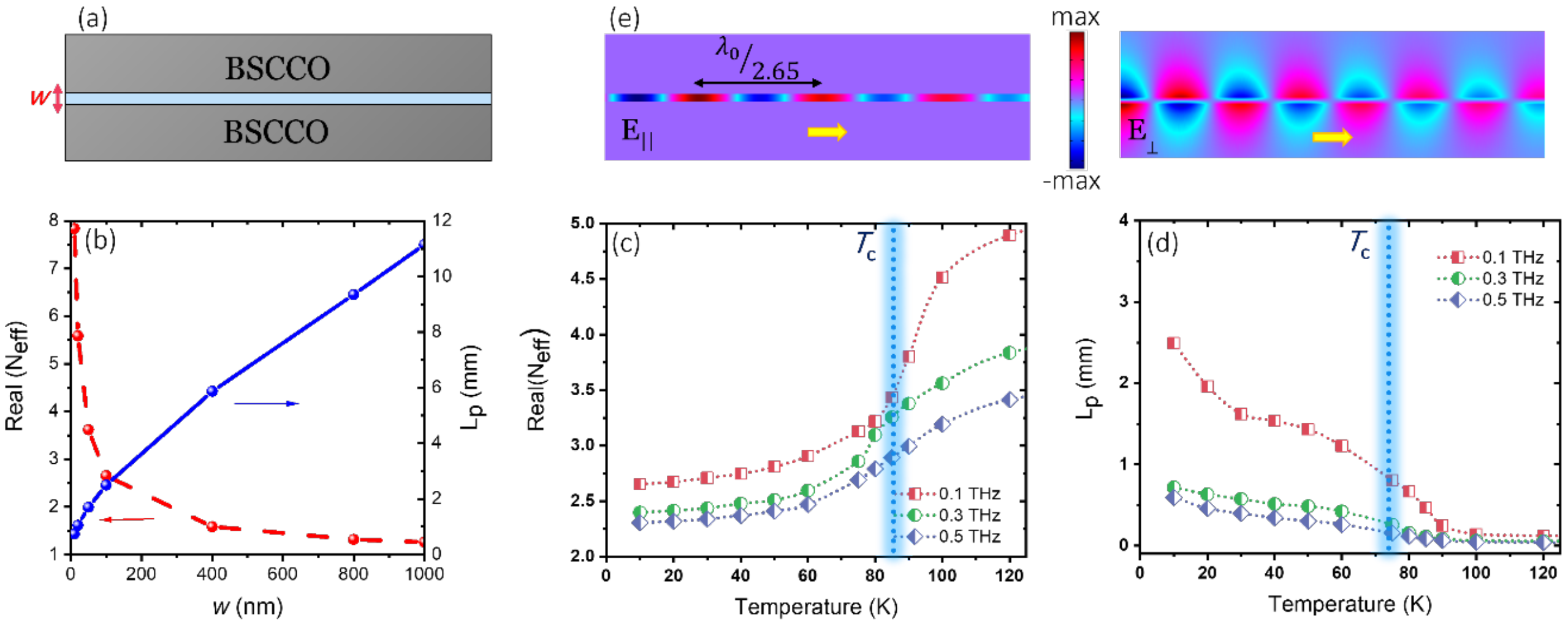

Fig. 1. Schematic diagram of (a) the proposed SDS BSCCO plasmonic waveguide, (b) the real part of the mode effective refractive index (Neff) and propagation length (Lp) as a function of waveguide gap width at f= 0.1 THz. (c) Neff and (d) Lp as a function of temperature for different frequencies when w=100 nm. Here, the vertical dashed lines show the Tc of BSCCO. (e) The parallel and perpendicular component of the electric field to the mode propagation direction with w= 100 nm, at f= 0.1 THz and T= 10 K. The mode wavelength is squeezed to the free space wavelength (λ0) divided by 2.65 which is the effective refractive index of the waveguide at T=10 K.

## Superconductor/Dielectric/superconductor plasmonic waveguide

The proposed SDS THz plasmonic waveguide modulator device is shown schematically in Fig. 1 (a). The device is composed of two slabs of BSCCO film with an air gap between them where SPPs propagate. The frequency and temperature-dependent ab-plane complex conductivity of BSCCO is extracted from the THz time-domain spectroscopy (TDS) data (see Fig. A1) [44,45]. The propagation constant (β) of the supported mode of the waveguide is obtained by calculating the eigenvalues of the wave equation. After the calculation of β, the refractive index ($N_{eff}$) and the propagation length ($L_p$) are derived from [46,47]

$$N_{\text{eff}} = \text{Real}\ (\beta)/\text{k}_0\ , \tag{1}$$

$$L_{\text{p}} = 1/2\ Imag(\beta), \tag{2}$$

where $k_0$ is the free space wavevector. In Fig. 1 (b), we show the computed effective refractive index and propagation length of the SDS waveguide as a function of gap width at $T$=10 K and $f$=0.1 THz. The effective refractive index of the guided mode is higher than the air refractive index and is controllable by the size of the gap and the refractive index of the superconductor. As the gap width increases, the effective refractive index decreases, and the propagation length increases due to less electromagnetic field penetration into the superconductor. As it is clear from this figure, there is a tradeoff between the effective refractive index and propagation length. The effective refractive index is the indicator of localization of the field to the superconductor/air interface and squeezing of the SPPs’ wavelength. Therefore, we consider the gap width of the SDS waveguide to be w=100 nm, to have the largest possible propagation length at a reasonable mode confinement percentage.

To understand the thermal behaviour of the plasmonic waveguide, we examine its modal properties. Figures. 1 (c) and (d) show the effective refractive index and SPPs propagation length as a function of temperature. We also analytically calculate the $N_{eff}$ and $L_p$ of the SDS waveguide from the propagation constant of the mode ($\beta$). For gap width $w$, $\beta$ can be calculated analytically by the Fabry-Perot condition as [48]:

$$\beta = k_0 \sqrt{1 + i \frac{2}{k_0 w \sqrt{\varepsilon_{BSCCO}/\varepsilon_{air}}}} \tag{3}$$

where $c$ is the speed of light, and $\omega$ is the frequency of the applied electromagnetic field. The numerical simulation and analytical calculations have the exact agreement as seen in Figs. 1 (c) and (d). In all frequencies, the refractive index of the SDS waveguide decreases with a rise in temperature and the propagation length of SPPs decreases. This is attributed to the increase in loss of the superconducting BSCCO part of the SDS waveguide with increasing temperature. With the temperature rise more superconducting particles break into quasiparticles which is shown as a reduction in the real part of permittivity of BSCCO (see Fig. A1). Furthermore, the frequency dependence of the modal properties shows that the refractive index of the SDS waveguide is higher and the propagation length of SPPs is larger in lower frequencies. With decreasing frequency, there is a growth in the absolute value of the real part of the permittivity of BSCCO leading to a reduction in its Ohmic losses and the growth of propagation length of SPPs. In addition, we display the parallel and perpendicular component electric field distributions to the SPP propagation direction at $T$=10 K and $f$=0.1 THz in Fig. 1 (e). It shows that the electric field has a component along the propagation direction, so it is a transverse magnetic (TM) mode. It also displays that the SPP wavelength squeezes to the free space wavelength (3 mm) divided by 2.65, which is the effective refractive index of the waveguide at $T$=10 K (observed in Fig. 1 (b)). Therefore, the SPP wavelength is 1.132 mm.

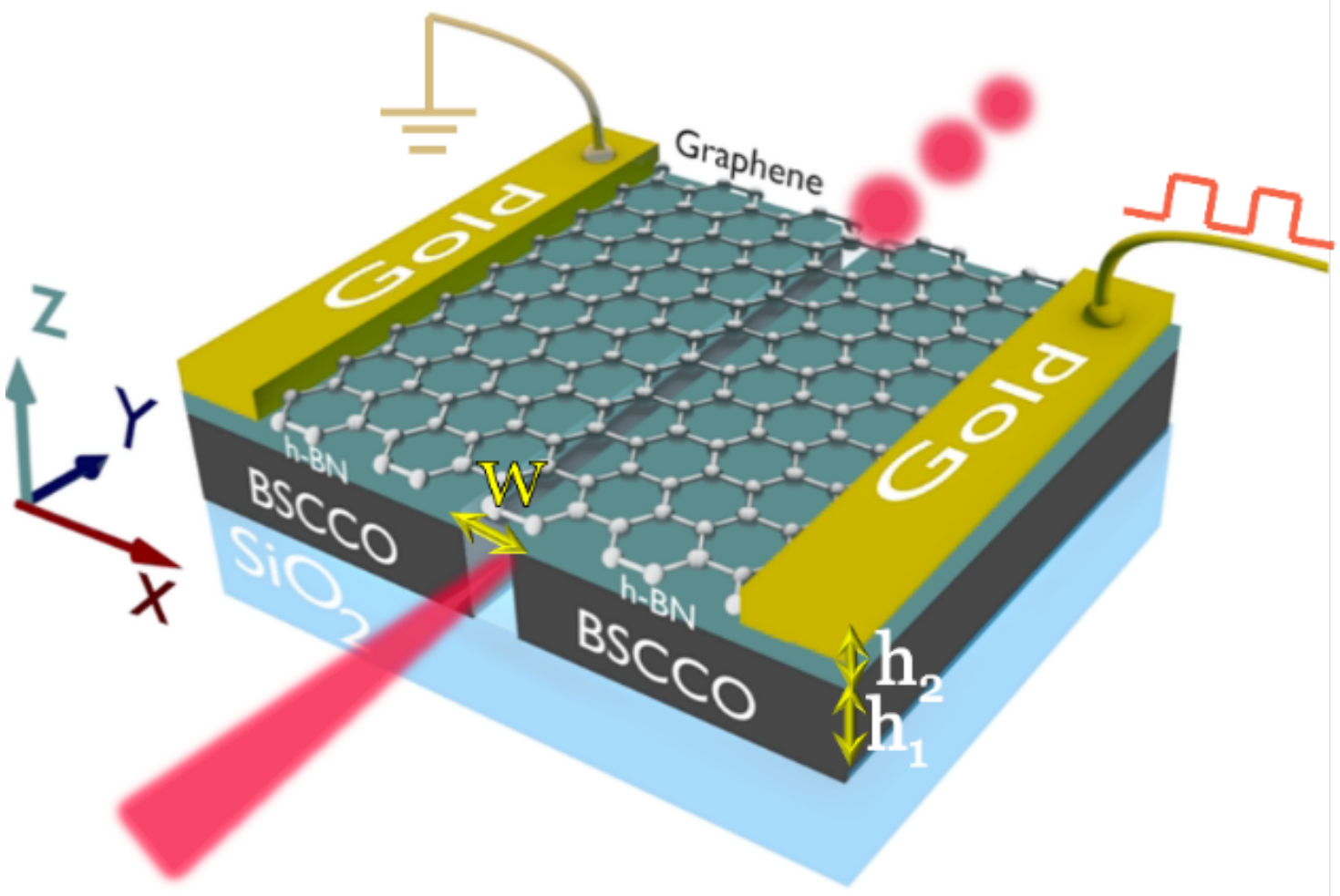

Fig. 2. The proposed voltage tunable all vdWs hybrid slot nanoplasmonic waveguide modulator. SPPs propagate through the air slot. Here, h1 is the BSCCO thin film thickness and w is the slot width, with the h-BN height h2=20 nm.

## slot plasmonic modulator

The slot plasmonic modulator consists of BSCCO thin film with an air slot in the middle of it, placed on a $SiO_2$ substrate with a refractive index of 3.9. BSCCO is covered with a 20 nm thick hexagonal boron nitride (h-BN) thin film. The relative permittivity of h-BN is set to 4 [49] which is close to the relative permittivity of $SiO_2$. In addition, Graphene is considered to be on top of the h-BN thin film. The implementation of h-BN layer with a low refractive index, between BSCCO and the graphene layer, results in lower propagation loss of the waveguide due to the weaker electromagnetic field intensity at the graphene’s surface [20]. Here, the absorption coefficient ($\alpha$) and the mode confinement ($\Gamma$) in the slot of the mode are derived from [46,47]

$$\alpha = 2\ \mathrm{Imag}(\beta), \tag{4}$$

$$\Gamma = \frac{\int_{\mathrm{slot}} \mathrm{Re}\{\mathrm{E} \times \mathrm{H}^* \cdot \mathrm{n}\}\ \mathrm{dA}}{\int_{\mathrm{total}} \mathrm{Re}\{\mathrm{E} \times \mathrm{H}^* \cdot \mathrm{n}\}\ \mathrm{dA}}, \tag{5}$$

where $E$ and $H^*$ are the electric and magnetic field vectors, respectively, and $n$ is the normal unit vector in the $y$-direction (see Fig. 2). Moreover, the normalized field enhancement on the graphene’s surface is obtained using the equation

$$\eta = \frac{\int_{\mathrm{graphene's\ surface}} |E|^2\ \mathrm{dx}}{\int_{\mathrm{graphene's\ surface}} \mathrm{Re}\{\mathrm{E} \times \mathrm{H}^* \cdot \mathrm{n}\}\ \mathrm{dx}} \tag{6}$$

## Mechanism of Electrical Tuning of Hybrid Waveguide Modulator

The graphene conductivity contains the contribution of both carrier intraband and interband transitions [19]

$$\sigma(\omega) = \sigma_{intra}(\omega) + \sigma_{inter}(\omega) \tag{7}$$

$$\sigma_{intra}(\omega) = i \frac{e^2 k_B T}{\pi \hbar^2} \frac{1}{\omega + i\tau^{-1}} [\frac{\mu_c}{k_B T} + 2 \ln \left( exp \left( -\frac{\mu_c}{k_B T} \right) + 1 \right)$$

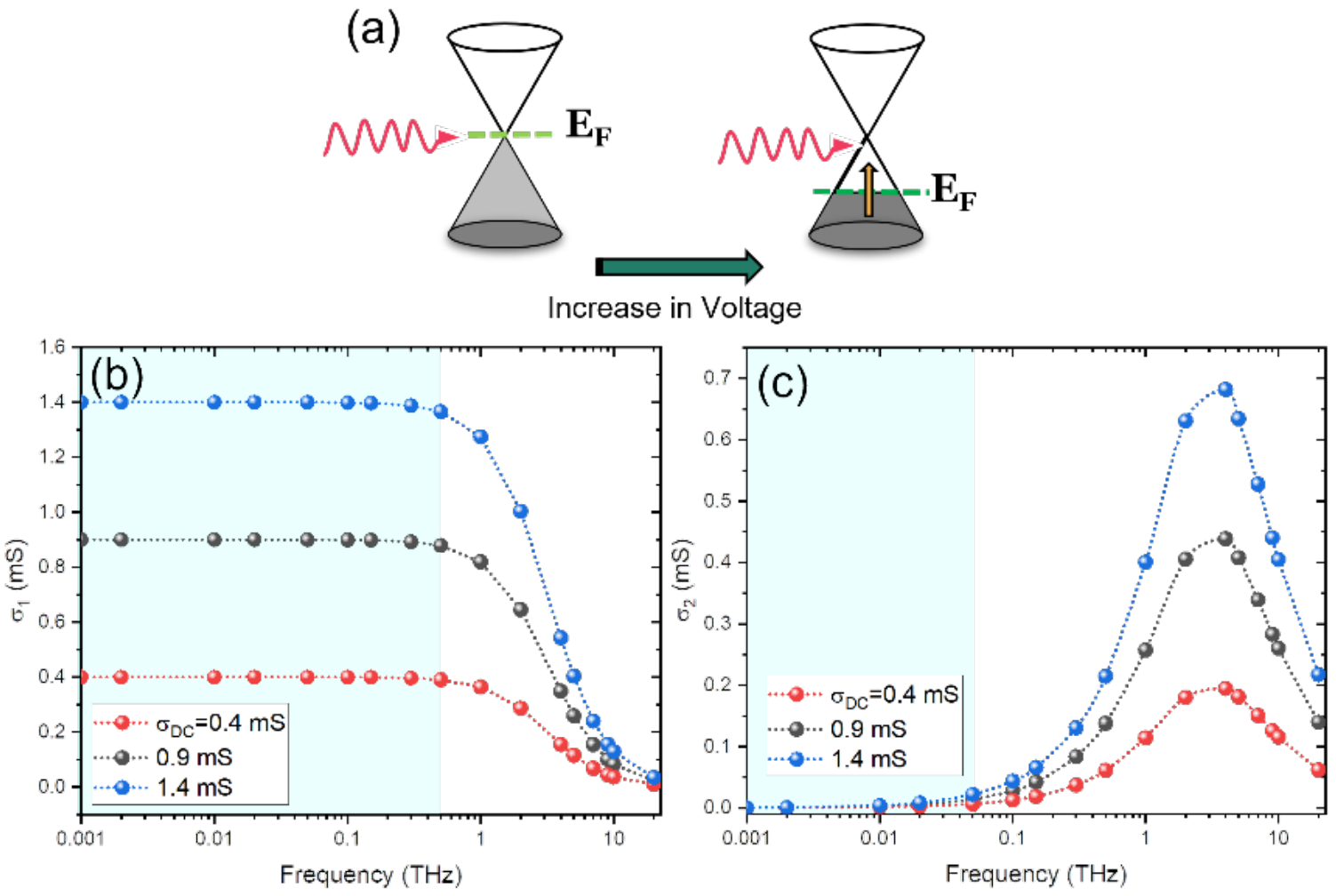

Fig. 3. (a) Schematic energy bands of graphene under different applied voltages showing the intraband transition. The frequency dependent real (b), and imaginary (c) part of graphene conductivity for graphene DC conductivity 0.4, 0.9 and 1.4 mS. The shaded cyan area shows where conductivity is constant.

$$\sigma_{inter}(\omega) = i\frac{e^2}{4\pi\hbar} ln\left[\frac{2|\mu_c| - \hbar(\omega + i\tau^{-1})}{2|\mu_c| + \hbar(\omega + i\tau^{-1})}\right]$$

Here, $\mu_c$ and $\tau$ are chemical potential and relaxation time, respectively.

The intraband transition is the primary mechanism that governs the electrical tuning of waveguide response by graphene in the DC to THz range [50]. This fundamental mechanism is depicted in Fig. 3 (a). The conductivity of graphene is dependent on the position of the Fermi level which can be changed by applying voltage. At the chosen range of frequencies, intraband transition from electron-occupied region to unoccupied region occurs and graphene behaves like a tunable metal. The intraband conductivity of graphene is almost temperature-independent in the chosen range of frequency [51]. A change in voltage can tune the density of available states. The measured DC conductivity of graphene $\sigma_{DC}$ as a function of applied DC voltage is reported in reference [52,53], which determines the available range of $\sigma_{DC}$ from 0.4 to 1.4 mS. At a drive voltage of Vg=100 V ($\sigma_{DC} =$0.4 mS), the Fermi level of graphene is close to the Dirac point. Therefore, the number of available states is few, and correspondingly the absorption is low. However, by decreasing voltage (rise in $\sigma_{DC}$), Fermi level moves away from the Dirac point and more states become available which increases graphene absorption and the DC conductivity. In our device, the zero voltage corresponds to the DC conductivity of $\sigma_{DC}$=0.9 mS and the maximum DC conductivity $\sigma_{DC}$=1.4 mS appears when the applied voltage is Vg=-120 V.
By considering Drude's weight of

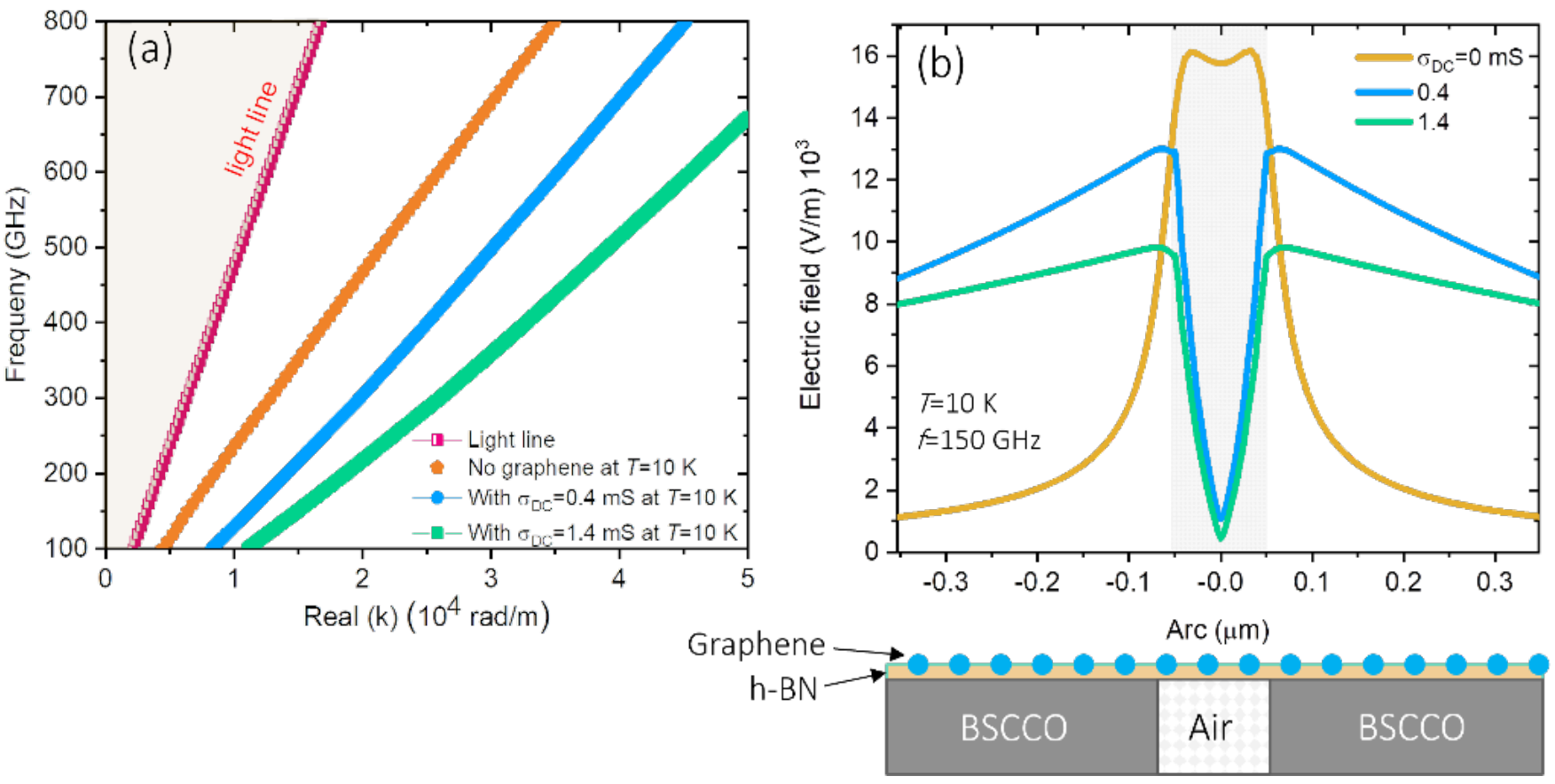

Fig. 4. (a) The dispersion relation of the waveguide’ mode at T=10 K when there is no graphene (orange line), with graphene DC conductivity of $\sigma_{DC}$=0.4 mS (blue line) and $\sigma_{DC}$=1.4 mS (green line). The magenta line shows the dispersion relation of light in free space. (b) Simulated electric field intensity at the graphene’s surface for graphene DC conductivity 0 (no graphene), 0.4 mS, and 1.4 mS. The bottom image displays the cross-section of the waveguide. The patterned area shows the gap. The plots are evaluated at *T*=10 K and *f*=150 GHz. In this figure, the slot width is w=100 nm and BSCCO height is h1=300 nm.

$$\sigma_{DC} = \frac{e^2 k_B T}{\pi \hbar^2} [\frac{\mu_c}{k_B T} + 2 \ln \left( exp \left( -\frac{\mu_c}{k_B T} \right) + 1 \right) \qquad (8)$$

The intraband conductivity in equation 6 can be expressed by a Drude model as

$$\sigma_{intra}(\omega) = i \frac{\sigma_{DC}}{\omega + i\tau^{-1}} \qquad (9)$$

where $\sigma_{DC}$ is the graphene DC conductivity [54].

As suggested by equation (8), the graphene conductivity when $\omega\tau \ll 1$ is approximately equal to its DC value and is almost frequency-independent.

By assuming the scattering value of $\tau$=50 fs [55,56] in equation (8), Fig. 3 (b) shows that the real part of graphene conductivity remains approximately constant to $\sigma_{DC}$ up to *f*=0.5 THz for different graphene DC conductivity. In contrast, Fig. 3 (c) shows that the imaginary part of graphene conductivity is approximately zero up to *f*=50 GHz.

To gain physical insight into the graphene effect on waveguide absorption, the dispersion relation of the free space (light line), waveguide without graphene, and waveguide with graphene DC conductivity of $\sigma_{DC}$ =0.4 mS and 1.4 mS are obtained at the temperature *T*=10 K and are depicted in Fig. 4 (a). Here the BSCCO height and slot width are set to 300 nm and 100 nm, respectively. The dispersion lines of the waveguide lie on the right side of the light line, showing that the waveguide supports a bound mode for the propagation of SPPs [12]. From the less slope of the blue line (waveguide with graphene supports a mode with a larger refractive index. The SPPs wavelength is defined as $\lambda_0 / N_{eff}$ where $\lambda_0$ is the wavelength in vacuum. Larger $N_{eff}$ for the mode of the waveguide with graphene results in a lower wavelength and more squeezing of light. In addition, the lower slope of the green line for the waveguide with graphene conductivity of $\sigma_{\mathrm{DC}}$=1.4 mS indicates the larger value of $N_{eff}$ in comparison to $\sigma_{\mathrm{DC}}$=0.4 mS.

To clarify this effect, the electric field distribution on the graphene (blue dotted line in the schematics) is shown in Fig. 4(b) for *T*=10 K and *f*=150 GHz. Here, the top curve is aligned according to the bottom image, which displays the cross-section of the waveguide. When there is no graphene on the surface of h-BN ($\sigma_{DC}$ =0 mS), an enhancement in the electric field within the slot area is observed. However, by considering the graphene in the structure, the electric field in the slot area declines significantly, while an enhancement is observed above the surface of h-BN. The graphene as a metallic surface contributes to increasing the electric field enhancement outside of the gap. In addition, it leads to the decoupling of two formed SPPs at the interface of BSCCO/air within the slot. With further increasing $\sigma_{\mathrm{DC}}$ of graphene, this decoupling is enhanced.

## Modulator Characteristics for Different Slot Dimensions

In the first step, we focus on the waveguide characteristics in the absence of graphene above h-BN. The real part of the refractive index, the waveguide absorption coefficient, and the mode confinement within the slot are shown in Fig. 5 for slot width between *w*=20 μm and *w*=100 μm and BSCCO height ranging from $h_1$=100 μm to $h_1$=500 μm. The refractive index and absorption coefficient of graphene (in (a) and (b)) initially decrease with BSCCO height and then increase with further growth of $h_1$. When $h_1$ is below 200 nm, the modal field is more enhanced on the four BSCCO edges within the slot region, and the two SPPs at each BSCCO/air interface are not fully coupled. Therefore, the rise in BSCCO height leads to the enhancement of this field and a reduction in refractive index and waveguide absorption.

It should be noted that the only absorptive media in the absence of graphene is BSCCO since the dielectric medium of the substrate is assumed to be lossless. With a further increase of $h_1$, the proportion of BSCCO film compensates for the enhancement of fields in the BSCCO edges and leads to the coupling of two SPPs. The larger BSCCO height results in a larger $N_{eff}$ and larger $\alpha$. Moreover, a reduction in $N_{eff}$ and $\alpha$ can be observed as slot width increases. With increasing the slot width, a decoupling in SPPs and a reduction in propagation constant results in lower $N_{eff}$ and lower absorption. The confinement of mode within the slot in Fig.5 (c) illustrates that a slot with a larger height and lower width has a greater mode confinement. Since larger slot height benefits from a larger proportion of the mode to be confined within the slot, and a smaller width facilitates a stronger coupling of SPPs.

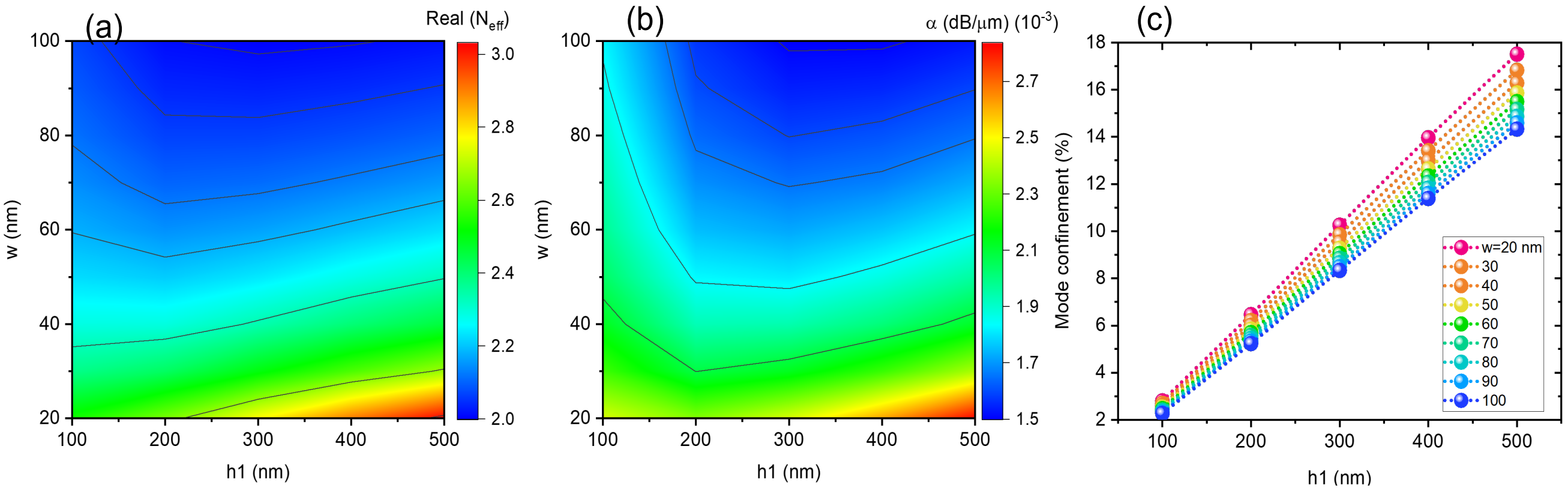

Fig. 5. (a) Real part of the mode effective refractive index ($N_{eff}$), (b) absorption coefficient α, and (c) mode confinement as a function of slot width (w) and BSCCO height (h1) for waveguide without graphene at *f*=150 GHz and *T*=10 K. The dashed lines are for eye-guide.

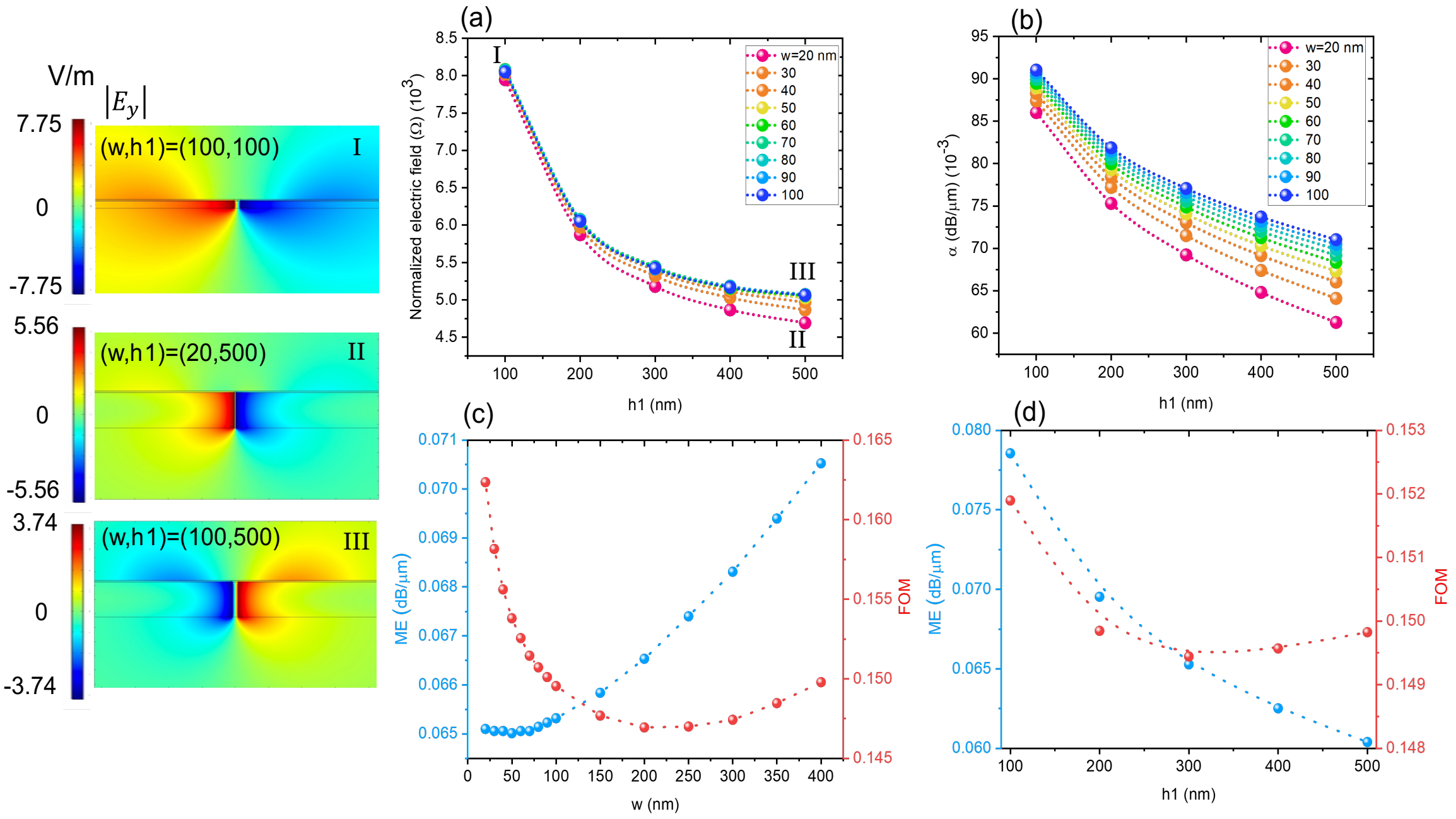

**Fig. 6.** (a) The normalized electric field enhancement on the graphene’s surface when the graphene DC conductivity is 0.4 mS (equivalent to $Vg$=100 V), the *y*-component of electric field for different values of $w$ and $h_1$ corresponds to the I to III in (a). (b) The absorption coefficient of the waveguide when the graphene DC conductivity is 0.4 mS. (c) Modulation efficiency (ME) and figure of merit (FOM) as a function of slot width for BSCCO height $h_1$=300 nm. (d) Modulation efficiency (ME) and figure of merit (FOM) as a function of BSCCO height for slot width $w$=100 nm. Here, temperature is set to $T$=10 K. The dashed lines are guides to the eye.

## Electrical Tuning for Different Slot Dimensions

In this section, we investigate the dependence of modal properties of waveguides with graphene on structural dimensions. The modal characteristics of the waveguide, including electric field enhancement on the graphene’s surface and absorption of the waveguide are shown in Fig. 6 (a) and (b) for graphene DC conductivity $\sigma_{\mathrm{DC}}$=0.4 mS (Vg=100 V), at frequency f=150 GHz, and at the lowest temperature $T$=10 K, which is far from $T_c$. The normalized electric field on the graphene’s surface in Fig. 6 (a) shows a decline in electric field value when the BSCCO height increases. As discussed earlier, the rise of BSCCO height results in the enhancement of mode within the gap. Therefore, electric field distribution on the graphene’s surface reduces. The comparison of the y-component of the electric field in I and III illustrates this reduction of the electric field on the surface of graphene and its enhancement within the slot.

Moreover, the investigation of slot width shows that with increasing the slot width, the electric field on the graphene surface increases. Similar to the effect of increasing h1, the growth of w results in the enhancement of mode within the slot and electric field on the surface. The comparison of the electric field in II and III can clarify this effect. The enhancement of the electric field on the graphene’s surface directly affects the waveguide absorption by increasing the absorption of the graphene layer. Consequently, the waveguide absorption in Fig. 6 (b) has the same trend as the electric field enhancement in Fig. 6 (a). Therefore, a waveguide with lower h1 and larger w has a larger absorption.

Modulation efficiency (ME) of the nanoplasmonic graphene integrated modulator is defined as the difference between the loss in the “*off*” and “*on*” states. The “*off*” state is when the applied voltage is zero at $\sigma_{\mathrm{DC}}$=0.9 mS and we considered the “on” state to be at $\sigma_{\mathrm{DC}}$=1.4 mS when the voltage is Vg=-120 V. The ME is obtained from [57]

$$\mathrm{ME} = \mathrm{A}_{\mathrm{off}} - \mathrm{A}_{\mathrm{on}} \tag{10}$$

$$\mathrm{A}_{\mathrm{off/on}} = 10\ (\log_{10}^{\mathrm{e}})\alpha_{\mathrm{off/on}} \tag{11}$$

where *A* is the optical loss and absorption coefficient ($\alpha$) can be calculated from equation (3).

In addition, the figure of merit (FOM) of the modulator can be obtained from

$$\mathrm{FOM} = (\alpha_{\mathrm{off}} - \alpha_{\mathrm{on}})/\alpha_{\mathrm{off}} \tag{12}$$

ME and FOM are investigated for different slot widths when the BSCCO height is at a constant value of $h_1$=300 nm and for different BSCCO heights when the slot width is $w$=100 nm.

Fig. 6 (c) shows that the modulation efficiency increases along with the slot width. Large slot width results in a larger electric field on the graphene’s surface and consequently larger ME. The ME reaches the value of 0.0705 dB/μm at $w$=400 nm. The FOM shows the confrontation of absorption shift and absorption in the “*off*” state. Both absorption shift (the numerator of FOM) and “*off*” state absorption (the denominator of FOM) increase for a wider slot. However, Fig. 6 (c) shows that the rise of “*off*” state absorption exceeds the rise of absorption change below $w$=200 nm and results in a fall of FOM from 0.162 to 0.146. After that, the remarkable rise of absorption shift above $w$=200 nm leads to the rise of FOM. In addition, the ME decreases from 0.078 dB/μm to 0.06 dB/μm with increasing the BSCCO thin film thickness. It indicates that a thicker BSCCO thin film provides lower ME (see Fig. 6 (d)). It is a result of a greater mode enhancement within the slot region and a lower electric field on the graphene’s surface. The fall of FOM over this range of BSCCO height is very small and it maintains around 0.15 in Fig. 6 (d).

## Electrical Tuning for Different Temperatures

In this section, we investigate the modal properties of the modulators at different temperatures. A gap width of w=100 nm and BSCCO height of h1=300 nm is chosen for the following analysis. Thus, the field is strongly confined in the air slot with an area as small as $\lambda_0/(0.02 \times 10\wedge 6) \times \lambda_0/(0.0066 \times 10\wedge 6) = \lambda_0\wedge 2/(134 \times 10\wedge 6)$ where $\lambda_0$=2 mm. The voltage dependence of the propagation refractive index ($N_{eff}$), and the absorption coefficient (α) of the waveguide are investigated at different temperatures ranging from $T$=10 K to $T$=90 K for BSCCO SPW and compared with gold SPW in Figs. 7 (a) and (b). Fig. 7 (c) shows the temperature-dependent modulation efficiency ME, and the figure of merit FOM. The coupling of two formed SPPs at the interface of BSCCO(Gold)/air is perturbed by the presence of graphene. With increasing the voltage from Vg=-120 V to Vg=100 V, the light-graphene interaction decreases as a result of the fall of the inductive (imaginary) part of graphene conductivity with decreasing of $\sigma_{\mathrm{DC}}$. Therefore, the electric field on the graphene’s surface and the effective refractive index of the mode decreases in Fig. 7 (a).

In “*off*” state, $N_{eff}$ is 4.29 for BSCCO waveguide at T=10 K, so the field is confined with an area of $\lambda_g\wedge 2/(7.28 \times 10\wedge 6)$, where $\lambda_g = \lambda_0/N_{eff}$ is the guided wavelength inside the waveguide. As in “on” state, in this temperature, $N_{eff}$ is 4.77, the confinement will increase to $\lambda_g\wedge 2/(5.89 \times 10\wedge 6)$.

In addition, the real part of graphene conductivity, which shows the loss, drops with a rise in voltage. Therefore, the available free states for electron scattering decrease. It leads to a reduction of the absorption coefficient of graphene and consequently absorption of the whole waveguide (see Fig. 7 (b)).

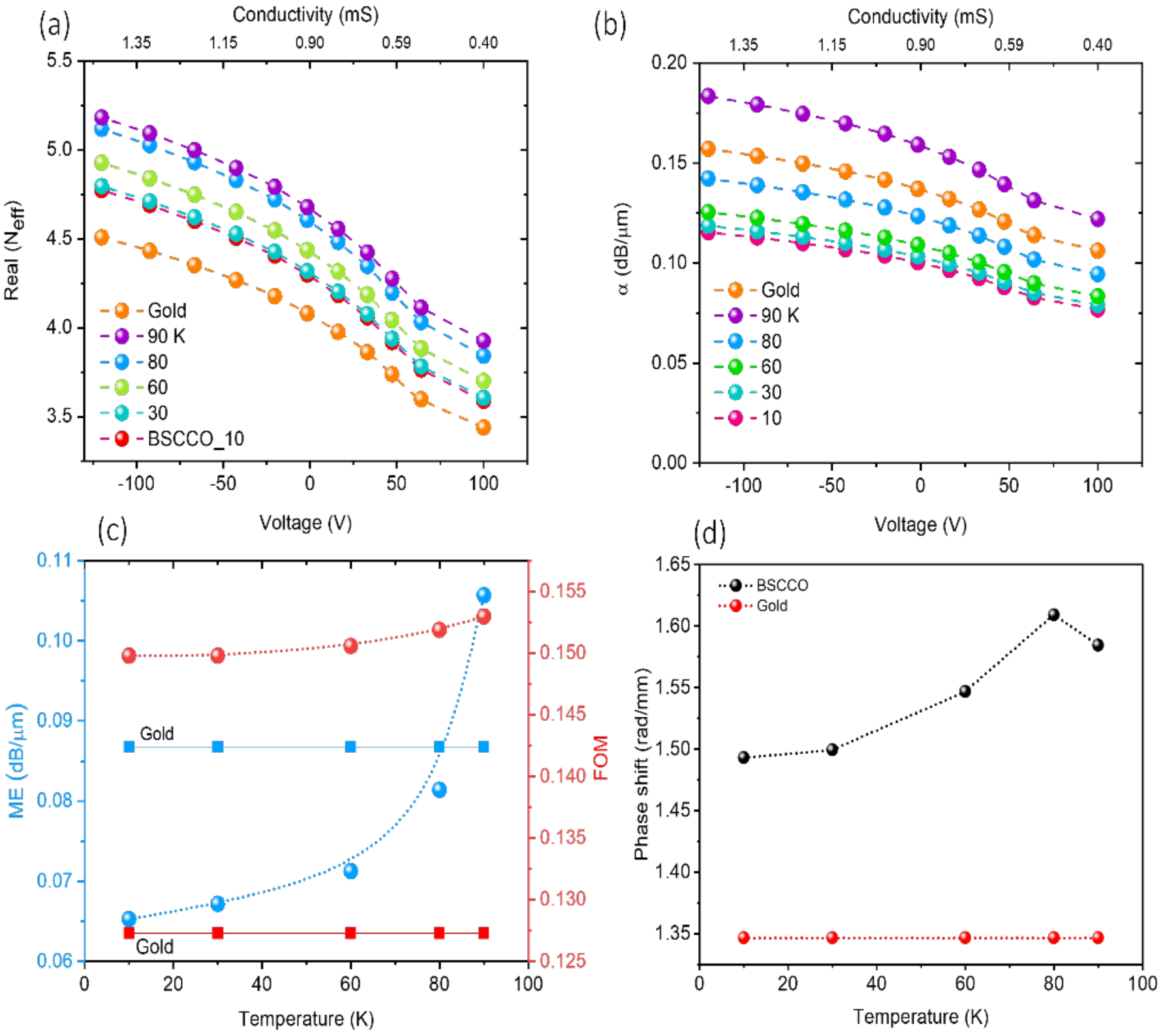

Fig. 7. (a) Real part of effective refractive index ($N_{eff}$) and (b) absorption coefficient (α) as a function of different graphene DC conductivity for BSSCO SPW at the different temperatures and gold SPW at $f$=150 GHz. (c) Modulation efficiency (ME) and figure of merit (FOM) as a function of temperature. (d) Normalized phase shift of the BSCCO and gold CPW at different temperature. The dashed lines are for eye-guide.

On the other hand, $N_{eff}$ and α are found to increase with temperature. The superconducting part of the device is responsible for temperature tuning of the modulator device, while the properties of graphene, h-BN and substrate are independent of temperature [51]. By increasing the temperature, the inductive part of BSCCO permittivity ($|\varepsilon_1|$) decreases as a result of the reduction in spectral weight of Cooper pairs as shown in Fig. A1 [4445]. This results in a greater penetration of the modal field into the material and consequently a larger modal propagation constant. Therefore, it leads to an increase of $N_{eff}$ as shown in Fig. 7 (a). The larger absorption observed in Fig. 6 (b) is the outcome of a larger loss in BSCCO. Additionally, a comparison with gold SPW shows the larger absorption coefficient (lower propagation length) of this SPW when the circuit temperature is below Tc of BSCCO, however lower absorption coefficient of gold SPW in comparison to BSCCO SPW at *T*=90 K declare larger propagation length of gold SPW about Tc of BSCCO. It is important to emphasise that the primary objective of this waveguide is to operate under cryogenic conditions. So, the shorter propagation length of gold waveguide at cryogenic temperature indicates that it offers no significant advantage over BSCCO waveguide. Furthermore, adopting an all BSCCO circuit incorporating both BSCCO emitter and detector would simply the overall device fabrication process by eliminating another step for fabrication of gold waveguide for signal transmission.

The ME as a function of temperature is shown in Fig. 7 (c). The ME rises from 0.065 dB/μm at *T*=10 K to 0.0105 dB/μm at *T*=90 K. At higher temperatures, the waveguide exhibits more loss (see Fig. 7 (b)) and the coupling of two formed SPP is weaker. Therefore, the application of voltage on graphene can more easily decouple the SPPs at higher temperatures. The larger decoupling and consequently larger absorption results in larger ME. Additionally, here, comparison of BSCCO SPW’s ME with gold shows lower ME of gold above $T_c$ of BSCCO and larger ME below $T_c$. Furthermore, FOM of BSCCO SPW has a slight rise from 0.15 to 0.153 in the total range of temperature. This further highlights the inferior performance of gold-based SPWs compared with their BSCCO-based counterparts.

The ability to control the phase response is vital for development of tunable waveguide. As the plasmonic wave propagate through the waveguide the phase is accumulated, and it directly can be used in a wide range of broadband applications, including antenna arrays for beam steering [58], signal processing [59] and interference cancellation [60].

Here, the phase change for a waveguide with length L, between voltage “*off*” and “*on*” states can be defined as

$$\Delta\phi = \frac{2\pi}{\lambda_0}\Delta n_{eff}L \tag{13}$$

$$\Delta n_{eff} = n_{eff}(off) - n_{eff}(on) \tag{14}$$

Figure. 7 (c) compares the temperature-dependent phase shift per unit length of BSCCO and gold waveguides at 0.15 THz. The BSCCO waveguide exhibits a considerably higher phase shift, increasing from approximately 1.49 rad/mm at 10 K to a maximum of 1.61 rad/mm at 80 K, followed by a slight reduction at 90 K. In contrast, the gold waveguide is approximately 1.35 rad/m.

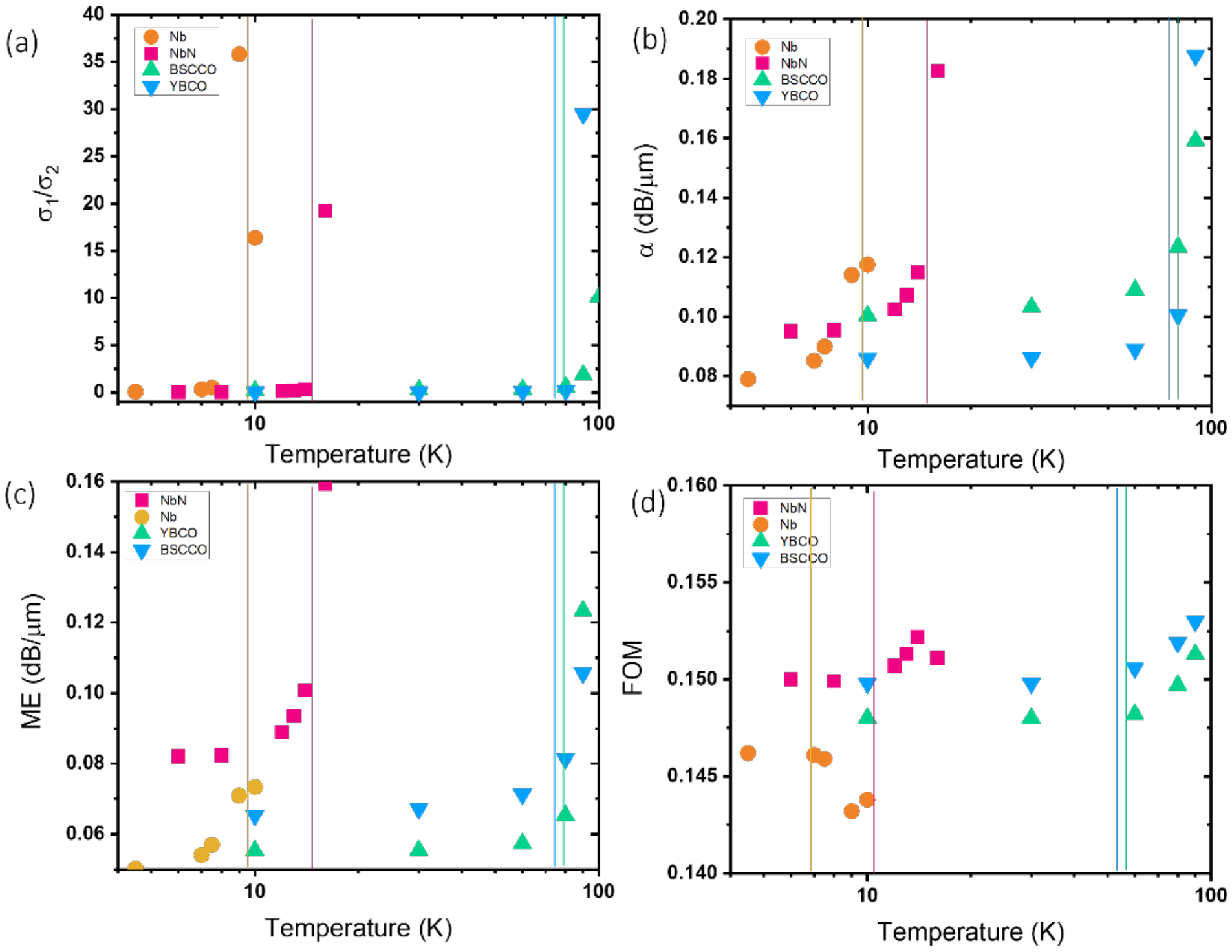

Fig. 8. (a) The ratio between real and imaginary conductivity, (b) the absorption coefficient of the waveguide at zero voltage. (c) Modulation efficiency, and (d) figure of merit of waveguides based on YBCO (blue curve), and BSCCO (red curve) at different temperatures. The plots are evaluated at *f*=150 GHz. In this figure, the slot width is w=100 nm and the superconductor height is h1=300 nm. The dashed lines are guides to the eye.

## Comparison with other Superconductors

Comparison of BSCCO waveguide with waveguide based on Nb ($T_c$ =9.2 K), NbN ($T_c$ =15.6 K) and YBCO ($T_c$ =88 K) as its close cuprate family is shown in Fig. 8. The parameter of the real part of conductivity divided by the imaginary part of conductivity at the frequency of $f$=150 GHz is shown in Fig. 8 (a) for different temperatures. This parameter shows the material’s loss. The loss of BSCCO is slightly larger than that of YBCO below $T_c$ and in the superconducting phase. While the loss of YBCO exceeds the BSCCO loss near $T_c$. For all superconductors, loss rises with increasing temperature. The absorption of all waveguides at zero voltage in Fig. 8 (b) follows the trend of loss in Fig. 8 (a). The absorption shows an upward trend with increasing temperature for all waveguides. In addition, the absorption of the BSCCO waveguide is higher in the superconducting phase and becomes lower than that of YBCO waveguide close to $T_c$. Comparing Nb and NbN waveguides to Cuprate waveguide shows that these waveguides have comparable absorption. Moreover, the ME of all superconducting waveguides rises along with the temperature, as shown in Fig. 8 (c). For all devices, the ME shows a slight increase below $T_c$, followed by a sharp rise close to $T_c$. The BSCCO waveguide has a larger ME compared to YBCO. However, NbN waveguide exceeds both Cuprate waveguides. In terms of FOM, a similar growth to ME with temperature can be seen. All waveguides show a growth in FOM with increasing temperature. Overall, the superconductor of BSCCO can perform slightly better in terms of modulation of light absorption compared to YBCO waveguide and lightly poorer than NbN waveguide.

## Discussion

BSCCO as a layered superconductor allows the propagation of both linear and nonlinear surface waves. Nonlinearity in BSCCO originates from the Josephson relation between the current density $J$ across the layers and the gauge-invariant phase difference $\varphi$ ($J \propto \sin \varphi$) [61]. On one hand, the supported mode in the waveguide under consideration is a quasi-TEM mode and the electric field has a small component along the z-axis (i.e., the c-axis direction in of BSCCO crystal). On the other hand, the Josephson plasma frequency of BSCCO approaches $f_p$=0.67 THz at $T$=20 K [62]. Therefore, the permittivity of the *ab*-plane crystallographic of BSCCO gradually loses its’ dominant role from 0.15 THz with increasing frequency in SPPs’ propagation characteristic of the waveguide. This is due to the transition of BSCCO phase in the c-axis, from the superconducting phase (characterized by negative permittivity) to the dielectric phase (characterized by positive permittivity) above the Josephson plasma frequency. In this way, the component of the electric field along the c-axis and consequently the nonlinear effect in BSCCO has more fluence at higher frequencies. This nonlinearity in BSCCO offers exciting applications such as slowing down of light and pumping of weaker waves by stronger one [63]. It opens new avenues for controlling SPPs in BSCCO waveguides.

## Conclusions

In conclusion, we have introduced a hybrid graphene–superconductor nanoplasmonic waveguide for electrically tunable amplitude and phase modulation of THz radiation at deeply subwavelength scales. By combining the distinctive electrodynamic properties of high-temperature superconductors with the electrically tunable conductivity of graphene, we reveal a mechanism for controlling plasmonic mode coupling, electromagnetic confinement and propagation loss. At 150 GHz, the proposed graphene–h-BN–BSCCO architecture supports electromagnetic waveguiding through a 100 nm slot, with a predicted amplitude modulation efficiency of 0.065 dB $\mu m^{-1}$ and phase tunability of 1.49 rad $mm^{-1}$ at 10 K. Comparison with an equivalent gold-based waveguide highlights the advantages of superconducting electrodynamics, including reduced propagation loss, approximately 10% enhanced phase tunability and an 18% improvement in the amplitude-modulation figure of merit, despite a lower absolute amplitude modulation efficiency. Furthermore, comparative investigations of Nb, NbN, YBCO and BSCCO reveal the critical role of superconducting material properties in balancing electromagnetic confinement, dissipation, electrical tunability and operating temperature. These results provide design guidelines for engineering hybrid two-dimensional material–superconductor nanophotonic devices. Beyond its modulation functionality, the proposed architecture offers a distinctive opportunity to exploit the intrinsic Josephson electrodynamics of BSCCO for integrating coherent THz radiation generation with electrically programmable electromagnetic control. The convergence of superconducting electrodynamics and gate-tunable two-dimensional materials opens new research directions in active superconducting nanophotonics, with the potential to realise integrated THz circuits combining coherent radiation generation, guiding, amplitude and phase modulation, and detection within a unified material platform. Such architectures could underpin future compact THz communication systems, cryogenic signal processing and quantum photonic technologies.

# Appendix

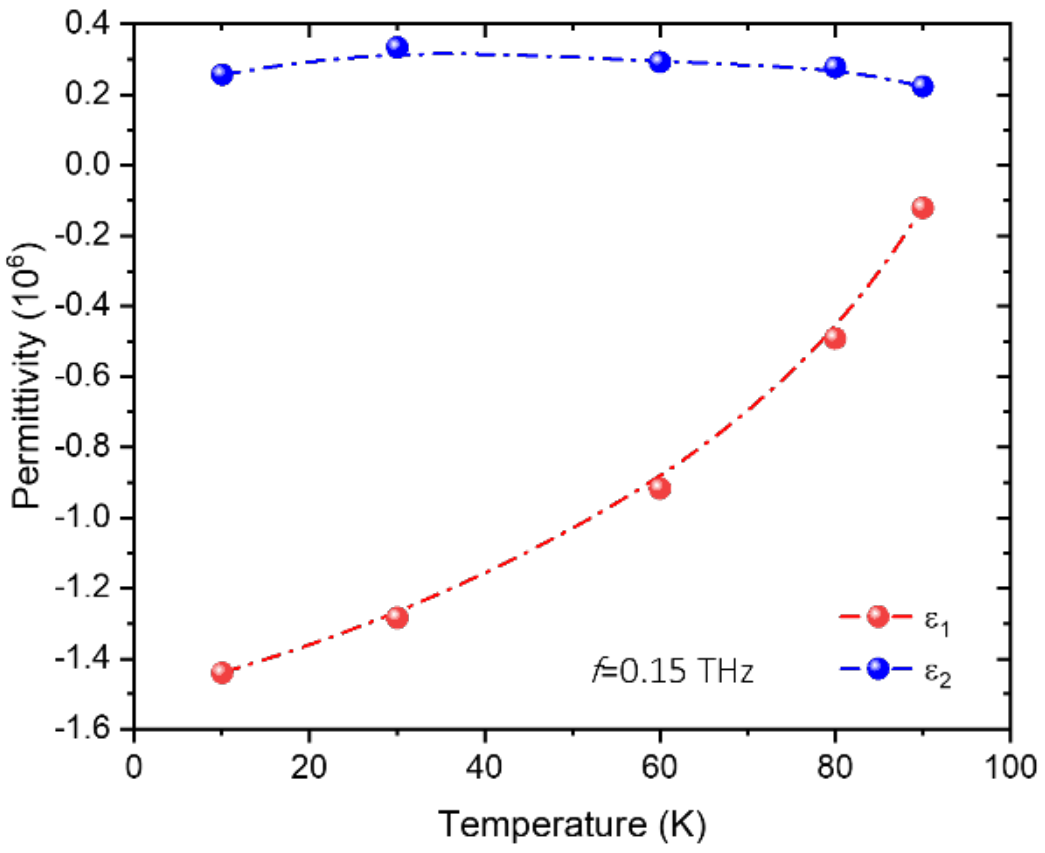

Fig. A1: The ab-plane real part and imaginary part of permittivity of BSCCO film at f=0.15 THz for different temperatures.

# Conflicts of interest

“There are no conflicts to declare”.

# References

1. Youssefi, A. *et al.* A cryogenic electro-optic interconnect for superconducting devices. *Nat. Electron.* **4**, 326–332 (2021).
2. Eltes, F. *et al.* An integrated optical modulator operating at cryogenic temperatures. *Nat. Mater.* **19**, 1164–1168 (2020).
3. Usami, K. & Nakamura, Y. A photonic link for quantum circuits. *Nat. Electron.* **4**, 323–324 (2021).
4. Lecocq, F. *et al.* Control and readout of a superconducting qubit using a photonic link. *Nature* **591**, 575–579 (2021).
5. Pan, Y. *et al.* Compact substrate-removed thin-film lithium niobate electro-optic modulator featuring polarization-insensitive operation. *Opt. Lett.* **47**, 1818 (2022).
6. Savinov, V., Delfanazari, K., Fedotov, V. A. & Zheludev, N. I. Giant nonlinearity in a superconducting sub-terahertz metamaterial. *Appl. Phys. Lett.* **108**, 101107 (2016).
7. Zhang, M. & Delfanazari, K. Orthogonal Frequency-Division Multiplexing Continuous-Variable Terahertz QKD for Large-Scale Wireless Quantum Communication. *IEEE Trans. Quantum Eng.* **7**, 4100913 (2026).
8. Zhang, M., Pirandola, S. & Delfanazari, K. Millimetre-waves to Terahertz SISO and MIMO Continuous Variable Quantum Key Distribution. *IEEE Trans. Quantum Eng.* 1–11 (2023) doi:10.1109/TQE.2023.3266946.
9. Liu, M. *et al.* A graphene-based broadband optical modulator. *Nature* **474**, 64–67 (2011).
10. Phare, C. T., Daniel Lee, Y. H., Cardenas, J. & Lipson, M. Graphene electro-optic modulator with 30 GHz bandwidth. *Nat. Photonics* **9**, 511–514 (2015).
11. Ansell, D. *et al.* Hybrid graphene plasmonic waveguide modulators. *Nat. Commun.* **6**, 2–7 (2015).
12. Mittendorff, M., Li, S. & Murphy, T. E. Graphene-Based Waveguide-Integrated Terahertz Modulator. *ACS Photonics* **4**, 316–321 (2017).
13. Ji, L. *et al.* Design of an Electro-Absorption Modulator Based on Graphene-on-Silicon Slot Waveguide. *IEEE Photonics J.* **11**, 1–11 (2019).
14. Kindness, S. J. *et al.* A Terahertz Chiral Metamaterial Modulator. *Adv. Opt. Mater.* **8**, 1–8 (2020).
15. Locatelli, A., Town, G. E. & De Angelis, C. Graphene-based terahertz waveguide modulators. *IEEE Trans. Terahertz Sci. Technol.* **5**, 351–357 (2015).
16. Zheng, K. *et al.* Ultra-compact, low-loss terahertz waveguide based on graphene plasmonic technology. *2D Mater.* **7**, (2020).
17. Kalhor, S. *et al.* Millimeter-Wave-to-Terahertz Superconducting Plasmonic Waveguides for Integrated Nanophotonics at Cryogenic Temperatures. *Materials (Basel).* **14**, 4291 (2021).
18. Cattaneo, R., Borodianskyi, E. A., Kalenyuk, A. A. & Krasnov, V. M. Superconducting Terahertz Sources with 12% Power Efficiency. *Phys. Rev. Appl.* **16**, L061001 (2021).
19. Ono, M. *et al.* Ultrafast and energy-efficient all-optical switching with graphene-loaded deep-subwavelength plasmonic waveguides. *Nat. Photonics* **14**, 37–43 (2020).
20. Zhou, X., Zhang, T., Chen, L., Hong, W. & Li, X. A graphene-based hybrid plasmonic waveguide with ultra-deep subwavelength confinement. *J. Light. Technol.* **32**, 4199–4203 (2014).
21. Delfanazari, K. Chip-scale electrically driven superconducting coherent photon sources for quantum information processing. *Nat. Photonics* **19**, 1163–1177 (2025).

22. Kadowaki, K. *et al.* Quantum terahertz electronics (QTE) using coherent radiation from high temperature superconducting Bi2Sr2CaCu2O8+δ intrinsic Josephson junctions. *Phys. C Supercond. its Appl.* **491**, 2–6 (2013).
23. Delfanazari, K., Klemm, R. A., Joyce, H. J., Ritchie, D. A. & Kadowaki, K. Integrated, Portable, Tunable, and Coherent Terahertz Sources and Sensitive Detectors Based on Layered Superconductors. *Proc. IEEE* **108**, 721–734 (2020).
24. Kashiwagi, T. *et al.* Generation of electromagnetic waves from 0.3 to 1.6 terahertz with a high-Tc superconducting Bi2Sr2CaCu2O8+δ intrinsic Josephson junction emitter. *Appl. Phys. Lett.* **106**, 092601 (2015).
25. Tsujimoto, M. *et al.* Terahertz imaging system using high-T c superconducting oscillation devices. *J. Appl. Phys.* **111**, 123111 (2012).
26. Delfanazari, K. *et al.* Effect of bias electrode position on terahertz radiation from pentagonal mesas of superconducting Bi2Sr2CaCu2O8+δ. *IEEE Trans. Terahertz Sci. Technol.* **5**, 505–511 (2015).
27. Klemm, R. A. *et al.* Modeling the electromagnetic cavity mode contributions to the THz emission from triangular Bi2Sr2CaCu2O8+d mesas. *Phys. C Supercond. its Appl.* **491**, 30–34 (2013).
28. Benseman, T. M. *et al.* Observation of a two-mode resonant state in a Bi2Sr2CaCu2O8+δ mesa device for terahertz emission. *Phys. Rev. B* **100**, 144503 (2019).
29. Tsujimoto, M., Delfanazari, K., Kashiwagi, T., Hattori, T. & Kazuo Kadowaki. Terahertz Imaging System with On-Chip Superconducting Josephson Plasma Emitters for Nondestructive Testing. *IEEE Trans. Appl. Supercond.* **36**, (2026).
30. Delfanazari, K. *et al.* Study of coherent and continuous terahertz wave emission in equilateral triangular mesas of superconducting Bi2Sr2CaCu2O8+δ intrinsic Josephson junctions. *Phys. C Supercond. its Appl.* **491**, 16–19 (2013).
31. Tsujimoto, M. *et al.* Broadly tunable subterahertz emission from Internal Branches of the current-Voltage characteristics of superconducting Bi2Sr2CaCu2O8+δ single crystals. *Phys. Rev. Lett.* **108**, 107006 (2012).
32. Delfanazari, K. *et al.* Cavity modes in broadly tunable superconducting coherent terahertz sources. *J. Phys. Conf. Ser.* **1182**, 012011 (2019).
33. Tsujimoto, M. *et al.* Terahertz emission from a stack of intrinsic Josephson junctions in Pb-doped $Bi_2Sr_2CaCu_2O_{8+\delta}$. *Supercond. Sci. Technol.* **28**, 105015 (2015).
34. Delfanazari, K. *et al.* Terahertz oscillating devices based upon the intrinsic josephson junctions in a high temperature superconductor. *J. Infrared, Millimeter, Terahertz Waves* **35**, 131–146 (2014).
35. Cerkoney, D. P. *et al.* Cavity mode enhancement of terahertz emission from equilateral triangular microstrip antennas of the high-T c superconductor Bi2Sr2CaCu2O8 + δ. *J. Phys. Condens. Matter* **29**, 15601 (2017).
36. Delfanazari, K. *et al.* Tunable terahertz emission from the intrinsic Josephson junctions in acute isosceles triangular Bi2Sr2CaCu2O8+δ mesas. *Opt. Express* **21**, 2171 (2013).
37. Kashiwagi, T. *et al.* High temperature superconductor terahertz emitters: Fundamental physics and its applications. *Jpn. J. Appl. Phys.* **51**, 010113 (2012).
38. Zhang, M. *et al.* Tunable terahertz source on a chip with decade-long stability using layered-superconductor elliptical microcavities. *Phys. Rev. Appl.* **24**, 054012 (2025).
39. Kalhor, S. & Delfanazari, K. Ultrafast Terahertz Dynamics in Hybrid Van der Waals Superconductor-Topological Insulator Metamaterials. *Adv. Photonics Res.* **7**, e202500195 (2026).
40. Delfanazari, K. Ultrafast terahertz superconductor van der Waals metamaterial photonic switch. *Adv. Photonics Res. 2024,* **2400045**, 1–8 (2024).
41. Kalhor, S. *et al.* Thermal Tuning of High-Tc Superconducting Bi2Sr2CaCu2O8+δ Terahertz Metamaterial. *IEEE Photonics J.* **9**, 1DUMMU (2017).
42. Zhang, M., Xiong, Y. & Yoshihiko Kuzumi, Richard A. Klemm, Toshiaki Hattori, Kazuo Kadowaki, Manabu Tsujimoto, Takanari Kashiwagi, K. De. Chip-Scale Monolithic Terahertz Engine : A Low-Voltage , Electrically Tunable Superconducting Coherent Light Source. *Adv. Quantum Technol.* **9**, e70544 (2026).
43. Zuo, Y. *et al.* PDMS - Transferred BSCCO Flakes as Platform for On-chip High- T c Superconducting Coherent Terahertz Detector. *Opt. Quantum 2.0 Conf.* 7–8 (2026).
44. Mallozzi, R., Corson, J., Orenstein, J., Eckstein, J. N. & Bozovic, I. Terahertz conductivity and c-axis plasma resonance in Bi2Sr2CaCu2O8+δ. *J. Phys. Chem. Solids* **59**, 2095–2099 (1998).
45. Corson, J., Orenstein, J., Oh, S., O’donnell, J. & Eckstein, J. N. Nodal quasiparticle lifetime in the superconducting state of Bi2Sr2CaCu2O8+δ. *Phys. Rev. Lett.* **85**, 2569–2572 (2000).
46. Amarloo, H., Safavi & -Naeini, S. Slot plasmonic waveguide based on doped-GaAs for terahertz deep-subwavelength applications. *J. Opt. Soc. Am. a* **32**, 2189–2194 (2015).
47. Ono, M., Hata, M., Tsunekawa, M. & , Kengo Nozaki , Hisashi Sumikura, Hisashi Chiba, and M. N. Ultrafast and energy-efficient all-optical switching with graphene-loaded deep-subwavelength plasmonic waveguides. *Nat. Photonics* **14**, 37–44 (2020).
48. Tsiatmas, A., Fedotov, V. A., García De Abajo, F. J. & Zheludev, N. I. Low-loss terahertz superconducting plasmonics. *New J. Phys.* **14**, 115006 (2012).
49. Ryzhii, V. *et al.* Double-graphene-layer terahertz laser : concept , characteristics , and comparison Abstract : *Opt. Express* **21**, 31567–31577 (2013).
50. Sensale-Rodriguez, B. *et al.* Broadband graphene terahertz modulators enabled by intraband transitions. *Nat. Commun.* **3**, 1–7 (2012).

51. Wang, D. *et al.* Wideband Modeling of Graphene-Based Structures at Different Temperatures Using Hybrid FDTD Method. *IEEE Trans. Nanotechnol.* **14**, 250–258 (2015).
52. Kalhor, S. *et al.* Active terahertz modulator and slow light metamaterial devices with hybrid graphene-superconductor photonic integrated circuits. *Nanomaterials* **11**, 2999 (2021).
53. Kindness, S. J. *et al.* Active Control of Electromagnetically Induced Transparency in a Terahertz Metamaterial Array with Graphene for Continuous Resonance Frequency Tuning. *Adv. Opt. Mater.* **6**, 1–8 (2018).
54. Awan, S. A. *et al.* Transport conductivity of graphene at RF and microwave frequencies. *2D Mater.* **3**, (2016).
55. Tan, Y. W. *et al.* Measurement of scattering rate and minimum conductivity in graphene. *Phys. Rev. Lett.* **99**, 10–13 (2007).
56. Chen, X. Recent progress in graphene terahertz modulators. *Chinese Phys. B* **29**, 077803 (2020).
57. Hao, R. *et al.* Highly Efficient Graphene-Based Optical Modulator with Edge Plasmonic Effect. *IEEE Photonics J.* **10**, 1–7 (2018).
58. Nikfalazar, M. *et al.* Two-Dimensional Beam-Steering Phased-Array Antenna With Compact Tunable Phase Shifter Based on BST Thick Films. *IEEE Antennas Wirel. Propag. Lett.* **16**, 585–588 (2017).
59. Zhang, Y. & Pan, S. Broadband Microwave Signal Processing Enabled by Polarization-Based Photonic Microwave Phase Shifters. *IEEE J. Quantum Electron.* **54**, 1–12 (2018).
60. Farhang-Boroujeny, B. *Adaptive Filters: Theory and Applications*. (John Wiley & Sons, 2013).
61. Yampol’skii, V. A., Savel’ev, S., Rakhmanov, A. L. & Nori, F. Nonlinear electrodynamics in layered superconductors. *Phys. Rev. B - Condens. Matter Mater. Phys.* **78**, 1–9 (2008).
62. Kalhor, S., Savel’Ev, S. & Delfanazari, K. Engineering ultrastrong coupling between Josephson plasmon polaritons and subwavelength microcavity arrays in silicon/van der Waals layered superconductor heterostructure for terahertz hybrid circuit cavity quantum electrodynamics. *Phys. Rev. B* **106**, 245140 (2022).
63. Savel’ev, S., Yampol’skii, V. A., Rakhmanov, A. L. & Nori, F. Layered superconductors as nonlinear waveguides for terahertz waves. *Phys. Rev. B - Condens. Matter Mater. Phys.* **75**, 1–8 (2007).